\documentclass[conference]{IEEEtran}
\IEEEoverridecommandlockouts
\usepackage[T1]{fontenc}
\usepackage[utf8]{inputenc}
\usepackage{amsmath,amssymb,amsfonts,bm}
\usepackage{mathtools}
\usepackage{graphicx}
\usepackage[caption=false,font=footnotesize]{subfig}
\usepackage{booktabs}
\usepackage{multirow}
\usepackage{cite}
\usepackage{comment}
\usepackage{color}

\newcommand{\SE}{\mathrm{SE}}

\DeclareMathOperator*{\argmax}{arg\,max}
\DeclareMathOperator*{\argmin}{arg\,min}
\newcommand{\vx}{\mathbf{x}}
\newcommand{\vs}{\mathbf{s}}
\newcommand{\vr}{\mathbf{r}}
\newcommand{\vk}{\mathbf{k}}
\newcommand{\vz}{\mathbf{z}}

\newcommand{\vDelta}{\boldsymbol{\Delta}}

\newcommand{\gcal}{G$^2$Cal}

\begin{document}
\bstctlcite{BSTcontrol}  %

	\title{Geometric Calibration for Phase-free Sensing:\\Correlation on Groups, Fusion on Graphs}

	\author{\IEEEauthorblockN{Lorenzo Cazzella, Dario Tagliaferri, Matteo Matteucci}
		\IEEEauthorblockA{Dipartimento di Elettronica, Informazione e Bioingegneria, Politecnico di Milano, Milan, Italy\\
			E-mail (corresponding): lorenzo.cazzella@polimi.it}

		\thanks{This work was supported by CINECA (Italian inter-university consortium for supercomputing) under the ISCRA-C ``RADARAI'' and ``PIML4SIM'' grants. This work was also supported by the NVIDIA Academic Grant Program under the ``Physics-Informed AI-based Channel Simulation for V2X Communications'' project.}}

	\maketitle

	\begin{abstract}
		Distributed sensing in a wireless network requires the relative positions and clock offsets among nodes to be known to a fraction of the resolution cell, whereas on-board positioning and network timing provide meters and tens of nanoseconds. We present \gcal{} (groups- and graph-based calibration), which estimates both from the radar echoes alone, with no dedicated calibration transmissions. A pose error moves the monostatic image of a node rigidly, and a clock offset translates the envelope of a node pair in the bistatic-polar (range-sum) chart. Both are estimated by correlation and fused by robust least squares on the sensor graph. A lightweight residual network, initialized at the model-based estimator, is trained with the true calibration or with the perfectly synchronized image alone. On simulated random layouts of four radar nodes, with prior standard deviations of 1.5\,m in position, 0.5\textdegree{} in orientation and 50\,ns in clock offset, the untrained \gcal{} lowers the median relative position error of conventional image alignment from 219 to 96\,mm and the clock error from 731 to 48\,ps, with 16 instead of 520\,GFLOP per scene. The trained network reaches 65\,mm, with 94\% of the scenes below 20\,cm compared with 44\%, and generalizes without retraining from three to six nodes and down to 10\,dB of SNR. This makes \gcal{} a first step toward the online calibration of distributed sensing networks.
	\end{abstract}


	\section{Introduction}
	\label{sec:intro}

Distributed imaging is emerging in wireless networks thanks to integrated sensing and communication (ISAC), in addition to conventional multistatic radar \cite{liu2022isac,yajnanarayana2022multistatic, tebaldini2022urban}.
	The single-node images can be fused either coherently or incoherently. \emph{Coherent} fusion retains the carrier phase and synthesizes a single wide aperture, with the finest resolution the geometry allows \cite{gottinger2021coherent}. \emph{Incoherent}, or \emph{phase-free}, fusion uses the amplitude alone, improving the signal-to-noise ratio and the sharpness of the scene with a limited gain in resolution \cite{manzoni2023wavefield}.
	The choice between them depends mainly on the \textit{calibration} they demand. Nodes run on independent clocks and know their positions from on-board sensors, with errors of meters and tens of nanoseconds. Coherent fusion needs millimeters and picoseconds, beyond any on-board sensor or synchronization protocol, and requires sophisticated over-the-air techniques \cite{tagliaferri2024}. Phase-free fusion, instead, only needs positions within a fraction of the resolution cell and clocks within a fraction of the inverse bandwidth (fractions of a nanosecond) \cite{7485133}, the case considered here. %

Calibration concerns two coupled mismatches, the temporal reference of the nodes and their relative geometry. In asynchronous ISAC, timing offset, clock drift and carrier-frequency offset are estimated from communication signals or over-the-air procedures, often exploiting the line of sight \cite{Ding2025,zhang2022asynchronous,fenske2024constellation}. These methods align the clocks but not the imaging-grade relative \emph{pose} (position and orientation) of mobile nodes.
	The geometric calibration of distributed radars jointly estimates sensor positions, orientations, clock biases and target states by maximum likelihood, nonlinear least squares or alternating optimization \cite{Kazemi2020,Amiri2019,sakhnini2023bistatic,Jia2025} (often on extracted range, Doppler or angle measurements), and relies on calibration targets, trajectories, correspondences or overlapping fields of view \cite{Zhao2019,Grebner2022}.
	Image-based calibration, or co-registration, aligns single-node images to a reference by searching their relative pose correction. In the near field a pose hypothesis changes the bistatic delay of every pixel and deforms the ellipses of constant range sum, and evaluating it requires re-forming the image by back-projection. This is the strategy of \cite{tagliaferri2024}, an effective coarse stage whose cost grows with the number of hypotheses and which registers each node independently.

This paper addresses this gap with \gcal{}. Instead of re-forming images, it represents calibration errors as known transformations: a pose error acts rigidly on a monostatic image, and a clock offset translates the envelope of a bistatic pair along the range-sum coordinate of its bistatic-polar chart. Both are recovered by correlation, and the estimates of all node pairs are fused into node-wise corrections by robust group synchronization on the sensor graph \cite{rosen2019sesync,huber1964robust}, with no calibration targets and no image regeneration.
	A lightweight learnable residual module compensates the systematic biases of the correlation features.
	As common in many geometric learning approaches \cite{bronstein2021gdl}, the symmetries of the problem are built into the architecture instead of being learned.

The main contributions of this work are as follows:
	\begin{enumerate}
		\item We propose \gcal{}, a geometric coarse calibration for phase-free multistatic sensing, which estimates relative poses by correlating monostatic images over $\SE(2)$ and clock offsets by correlating bistatic envelopes, and fuses all pairwise estimates on the sensor graph without re-forming images during the search.

		\item We formulate \gcal{} as a geometric learning architecture, initialized at the model-based estimator, whose residual filters refine the features under model-enforced equivariance and graph consistency, trained with calibration labels or the phase-free image alone.

		\item We evaluate both the geometric estimator and its learnable refinement against image-domain co-registration in automotive sensing scenarios, quantifying accuracy, computational cost, and robustness to network size, SNR and scatterer anisotropy. On random automotive layouts, the untrained \gcal{} lowers the median error of the relative node positions from 219 to 96\,mm and the clock error from 731 to 48\,ps, and training reaches 65\,mm, with 16 instead of 520\,GFLOP per scene.
	\end{enumerate}
    Relying only on the sensing echoes, at a small fraction of the cost of co-registration, \gcal{} is a first step toward online calibration during network operation.

\section{System Model}
	\label{sec:model}

\begin{figure}[t]
		\centering
		\includegraphics[width=0.8\linewidth]{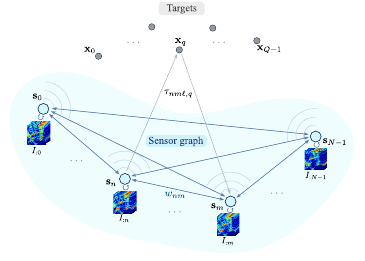}
		\caption{Sensing scenario: $N$ radar nodes image $Q$ targets and are modeled on the \textit{sensor graph}, through which the imaging data calibrate them.}
		\label{fig:sensor_graph}
		\vspace{-0.3cm}
	\end{figure}

We consider a wireless network, either radar or ISAC, composed of $N$ nodes over a 2D space, indexed by $n \in \{0, \dots, N-1\}$, the $n$-th located in $\mathbf{s}_n\in \mathbb{R}^2$. Each node operates both as transmitter and as receiver in full duplex, equipped with a single transmitting antenna and a receiving uniform linear array of $L$ elements with positions $\mathbf{s}_{n,\ell} = \mathbf{s}_n + \mathbf{Q}(\theta_n) \vr_\ell$, where $ \mathbf{Q}(\theta_n) \in \mathbb{R}^{2\times2}$ is the 2D rotation matrix of the $n$-th array by an angle $\theta_n$ in global coordinates, and $\vr_\ell$ denotes the relative position with respect to the array center. The nodes observe static scenes of $Q$ static scatterers at $\mathbf{x}_q\in \mathbb{R}^2$ on a common ground plane, as depicted in Fig.~\ref{fig:sensor_graph}.\footnote{Targets need not be strictly \textit{isotropic}, since phase-free imaging calibrates and fuses amplitudes only (Section~\ref{sec:aspect}). The assumption is that $\mathbf{x}_q$ is the same across pairs to within a fraction of the resolution of an individual pair, i.e., a few to tens of centimeters.}

	Node $n$ emits a signal $\xi_n(t)$ orthogonal to the others (in time, frequency or code), centered at the carrier $f_0$. With the frequency division multiplexing considered here it occupies $B/N$ of the total bandwidth $B$. Each node has its own independent clock, so the Rx signal carries unknown time, frequency and phase offsets with respect to the Tx one. We focus on the timing error of the baseband signal: the carrier phase is in fact used only in coherent imaging, and the frequency offset is compensated by known methods \cite{tagliaferri2024}, thus it is of no concern here. The model of the Rx signal at the $m$-th node, $\ell$-th antenna, due to the transmission from the $n$-th node, is
	\begin{equation}
		\begin{split}
			y_{nm\ell}(t) = &\sum_{q=0}^{Q-1} \alpha_q\, \beta_{nm\ell,q}\, \xi_n\big(t - \tau_{nm\ell,q} - \delta_{nm}\big)\\
			&\times e^{-j 2\pi f_0 (\tau_{nm\ell,q} + \delta_{nm})} + \nu_{nm\ell}(t),
		\end{split}
		\label{eq:rx}
	\end{equation}
	where: \textit{(i)} $\alpha_q$ is the complex scattering amplitude of the $q$-th target, depending on the radar cross section (RCS); \textit{(ii)} $\beta_{nm\ell,q} = \lambda_{0}/\left(4 \pi^2 \| \mathbf{x}_q- \mathbf{s}_n\| \| \mathbf{x}_q- \mathbf{s}_{m,\ell}\|\right)$ is the propagation path gain; \textit{(iii)} the time of flight (TOF) to-from a given location $\mathbf{x}$ in the environment is
	\begin{equation}
		\tau_{nm\ell}(\vx) = \frac{\|\vx - \vs_n\| + \| \vs_{m,\ell} - \vx \|}{c},
		\label{eq:tof}
	\end{equation} and the $q$-th target TOF follows by plugging $\mathbf{x}=\mathbf{x}_q$; \textit{(iv)} $\delta_{nm} = \delta_n - \delta_m$ is the differential clock offset between Tx $n$ and Rx $m$, identically zero for the monostatic pairs $n = m$.
	Finally, $\nu_{nm\ell}(t)$ is white Gaussian noise of variance $\sigma^2_\nu$, uncorrelated over nodes and antennas. The model is valid for comparably short time spans, where the phase noise is absorbed into a single phase term.

	The observations comprise $N^2$ \emph{pairs} $(n, m)$, \emph{monostatic} for $n = m$ and \emph{bistatic} otherwise. In general, both clock offsets and the \textit{pose} (i.e., position and orientation) of the sensors are unknown and their joint estimation using wireless over-the-air data goes under the name of \textit{calibration}.
	The only available measurements are the echoes from targets in the environment, thus the problem is identifiable only by selecting a reference sensor whose pose and clock are assumed error-free. In this work, we assume that nodes in the network are equipped with positioning sensors capable of providing prior pose information, namely, for the $n$-th sensor, $\bar{\mathbf{s}}_{n}$ and $\bar{\theta}_{n}$. Moreover, the network aligns the pulses so that the $\delta_{nm}$ stay within the pulse duration (standard deviation of tens of nanoseconds).

	Consider the $nm$-th sensor pair, and a generic estimated calibration vector $\widehat{\boldsymbol{\eta}}_{nm} = [\widehat{\mathbf{s}}_{n},\widehat{\theta}_{n}, \widehat{\mathbf{s}}_{m},\widehat{\theta}_{m}, \widehat{\delta}_{nm}] = [\widehat{\boldsymbol{\eta}}^{\rm pose}_{nm}, \widehat{\delta}_{nm}]$. The image of the environment can be formed with different methods according to whether prior information on the environment (e.g., sparsity) is available or not \cite{Potter2010_sparsity_radar_imaging}. In the more general case, where no prior information is available on the targets, matched filter, also known as \textit{back-projection} (BP), is employed \cite{manzoni2023wavefield}. The Rx signal is first sampled over time at $t= k /B$, yielding a total of $K$ time samples for each Tx-Rx pair, and the measurements are stacked in column vector $\mathbf{y}_{nm}\in \mathbb{C}^{KL}$ (antennas-time). Then, the environment reflectivity is made discrete with a set of $P$ pixels, $p\in\{0,\dots,P-1\}$, whose center is in $\{\mathbf{x}_p\}$, each characterized by its own complex reflectivity, gathered in vector $\boldsymbol{\alpha}
	=
	\begin{bmatrix}
		\alpha_0 & \cdots & \alpha_{P-1}
	\end{bmatrix}^{\mathsf T}
	\in\mathbb{C}^{P}$. In compact matrix form, the forward (observation) model writes:
	\begin{equation}
		\mathbf{y}_{nm} = \mathbf{A}_{nm}(\boldsymbol{\eta}_{nm}) \boldsymbol{\alpha} + \boldsymbol{\nu}_{nm},
	\end{equation}
	where the \textit{sensing matrix} $\mathbf{A}_{nm}(\boldsymbol{\eta}_{nm})\in \mathbb{C}^{KL \times P}$ is made explicitly dependent on the calibration $\boldsymbol{\eta}_{nm}$ and its entries are
	\begin{align}
		[\mathbf{A}_{nm}(\boldsymbol{\eta}_{nm})]_{k\ell,p} = \beta_{nm\ell,p} & \xi_n\left(\frac{k}{B}-\tau_{nm\ell}(\mathbf{x}_p,\!\boldsymbol{\eta}^{\rm pose}_{nm})-\delta_{nm}\right) \nonumber \\ & e^{- j 2 \pi f_0 (\tau_{nm\ell}(\mathbf{x}_p,\boldsymbol{\eta}^{\rm pose}_{nm})+\delta_{nm})},
	\end{align}
	where the TOF depends on the \textit{true} sensors' pose $\boldsymbol{\eta}^{\rm pose}_{nm}$ and it is therefore expressed as in \eqref{eq:tof}.
	Note that clock offsets are  \textit{coupled} to pose errors in the Rx signal.

	The matched filter assumes a
	calibration \(\widehat{\boldsymbol{\eta}}_{nm}\) and yields:
	\begin{equation}\label{eq:BP_matrix}
		\widehat{\boldsymbol{\alpha}}_{nm}
		= \mathbf{A}_{nm}^{\mathsf H}
		(\widehat{\boldsymbol{\eta}}_{nm}) \mathbf{A}_{nm}
		(\boldsymbol{\eta}_{nm}) \boldsymbol{\alpha} + \mathbf{A}_{nm}^{\mathsf H}
		(\widehat{\boldsymbol{\eta}}_{nm}) \boldsymbol{\nu}_{nm}.
	\end{equation}
	To make explicit the effect of a calibration mismatch, define the
	assumed and true total delays (i.e., TOF + clock offsets) and propagation amplitudes
	$   \widehat d_{\ell,p}
	\triangleq
	\tau_{nm\ell}\!\left(\mathbf{x}_p,\widehat{\boldsymbol{\eta}}_{nm}^{\mathrm{pose}}\right)
	+\widehat{\delta}_{nm}, \,
	d_{\ell,q}
	\triangleq
	\tau_{nm\ell}\!\left(\mathbf{x}_q,\boldsymbol{\eta}_{nm}^{\mathrm{pose}}\right)
	+\delta_{nm},\,
	\widehat{\beta}_{nm\ell,p}
	\triangleq
	\beta_{nm\ell}(\mathbf{x}_p;\widehat{\boldsymbol{\eta}}_{nm}^{\mathrm{pose}}), \,
	\beta_{nm\ell,q}
	\triangleq
	\beta_{nm\ell}(\mathbf{x}_q;\boldsymbol{\eta}_{nm}^{\mathrm{pose}})
	$.
	Equation~\eqref{eq:BP_matrix} can then be written component-wise as
	\begin{equation}
		I_{nm}(\mathbf{x}_p;\widehat{\boldsymbol{\eta}}_{nm}) = \widehat{\alpha}_{nm,p}
		=
		\sum_{q=0}^{P-1}
		\mathcal{H}^{nm}_{pq}
		\bigl(\widehat{\boldsymbol{\eta}}_{nm},\boldsymbol{\eta}_{nm}\bigr)
		\alpha_q
		+
		\widetilde{\nu}_{nm,p},
		\label{eq:bp-expanded}
	\end{equation}
	where $\widetilde{\nu}_{nm,p}
	=
	\left[
	\mathbf{A}_{nm}^{\mathrm H}
	\!\left(\widehat{\boldsymbol{\eta}}_{nm}\right)
	\boldsymbol{\nu}_{nm}
	\right]_p$
	is the back-projected noise (after the matched filter), and
	\begin{equation}
		\mathcal{H}^{nm}_{pq}
		=
		\sum_{\ell=1}^{L}
		\widehat{\beta}_{nm\ell,p}^{*}\beta_{nm\ell,q}
		\chi_n\!\left(\Delta d_{\ell,pq}\right)
		e^{j2\pi f_0\Delta d_{\ell,pq}}
		\label{eq:mismatched-psf-correlation}
	\end{equation}
	is the space-varying point spread function, where we have defined the sampled autocorrelation of the Tx signal $\xi_n(k/B)$ as $\chi_n(\Delta)
	\triangleq
	\sum_{k=0}^{K-1}
	\xi_n^{*}\!\left(\frac{k}{B}-\Delta\right)
	\xi_n\!\left(\frac{k}{B}\right)$,
	evaluated in the difference between the assumed and the true delay
	$\Delta d_{\ell,pq}
	\triangleq
	\widehat d_{\ell,p}-d_{\ell,q}.$
	Equations \eqref{eq:BP_matrix} and \eqref{eq:mismatched-psf-correlation} show that, when the calibration is exact, i.e.,
	\(\widehat{\boldsymbol{\eta}}_{nm}=\boldsymbol{\eta}_{nm}\), \eqref{eq:mismatched-psf-correlation} reduces to the usual point spread function, characterized by a main lobe and sidelobes, arising from off-diagonal terms of the cross-Gram matrix $\mathbf{A}_{nm}^{\mathsf H}
	(\boldsymbol{\eta}_{nm}) \mathbf{A}_{nm}
	(\boldsymbol{\eta}_{nm})$ \cite{manzoni2023wavefield}.
	Conversely, when \(\widehat{\boldsymbol{\eta}}_{nm}\neq \boldsymbol{\eta}_{nm}\), the replicas used by the matched filter are misaligned with the received echoes. A clock mismatch
	\(\widehat{\delta}_{nm}-\delta_{nm}\) enters every replica as the same additive delay, independently of the image pixel and of the receive-array element, translating the scene profile along the range-sum coordinate of the bistatic pair.
	An error in the positions or orientations used to evaluate the TOF changes the delay by an amount that depends on the considered pixel and, through the receive-array geometry, on the antenna element, producing a spatially varying distortion of the image.

	For each transmitter-receiver pair \((n,m)\), the phase-free image is formed by accumulating the magnitude squared of the complex BP images, i.e., $P_{nm}(\mathbf{x}_p;\widehat{\boldsymbol{\eta}}_{nm}) = |I_{nm}(\mathbf{x}_p;\widehat{\boldsymbol{\eta}}_{nm})|^2 $ formed with the assumed calibration \(\widehat{\boldsymbol{\eta}}_{nm}\). The multistatic phase-free image is then
	\begin{equation}
		P_{\mathrm{ph.free}}(\mathbf{x}_p;\widehat{\boldsymbol{\eta}})
		=
		\sum_{n,m}
		P_{nm}(\mathbf{x}_p;\widehat{\boldsymbol{\eta}}_{nm}).
		\label{eq:incoherent-fusion}
	\end{equation}
	When the calibration is correct, the response of a given scatterer is focused at the same pixel in every pairwise image, and the corresponding intensities add constructively in the fused map. Residual position or clock errors, instead, move or distort the pairwise responses relative to one another, so that their incoherent sum broadens and the image quality degrades.

\section{Geometric View}
	\label{sec:geometry}

	\subsection[A pose error is an SE(2) action on monostatic images]{A pose error is an $\SE(2)$ action on monostatic images}
	\label{sec:geo-coarse}

	The monostatic image \eqref{eq:bp-expanded} with $n = m$ depends on the scene only through the distances from the node center and its elements. Let the prior pose of node $n$ deviate from the true one by $\vDelta_n = \bar\vs_n - \vs_n$ in position and $\phi_n = \bar\theta_n - \theta_n$ in orientation. The image is then formed with the elements at
	\begin{equation*}
		\bar\vs_{n,\ell} = \bar\vs_n + \mathbf{Q}(\bar\theta_n)\vr_\ell = \vs_n + \vDelta_n + \mathbf{Q}(\phi_n)\mathbf{Q}(\theta_n)\vr_\ell,
	\end{equation*}
	i.e., the true array translated by $\vDelta_n$ and rotated by $\phi_n$ about its center. With $g_n \in \SE(2)$ the rigid motion $g_n \vx = \vs_n + \vDelta_n + \mathbf{Q}(\phi_n)(\vx - \vs_n)$, the pixel $g_n \vx$ has with respect to the prior array the distances that $\vx$ has with respect to the true one, and receives the same value. Hence,
	\begin{equation}
		I_{nn}(\vx;\, g_n) = I_{nn}^{\rm true}(g_n^{-1}\vx),
		\label{eq:shift}
	\end{equation}
	i.e., the image formed with the wrong pose is the true image moved rigidly by $g_n$. Equation~\eqref{eq:shift} is exact for one node. Two nodes see the same scatterers through point spread functions along different lines of sight. Therefore, their correlation over $\SE(2)$ peaks at their relative error $g_a g_b^{-1}$ up to a bias of a fraction of a resolution cell, which grows with the angle between the views and is down-weighted in Section~\ref{sec:graph} and compensated in Section~\ref{sec:learn}. Since only the phases are affected at sub-resolution scales, intensity images suffice.

	\subsection{A clock offset is a translation in the bistatic-polar chart}
	\label{sec:geo-clock}

	For a bistatic pair the curves of constant time of flight are ellipses with foci at the two nodes, which a pose error deforms instead of moving them rigidly. Unlike the monostatic image of Section~\ref{sec:geo-coarse}, a bistatic image is therefore not a group action of the true one, and the poses are estimated only from the monostatic images. In the range-sum (bistatic-polar) chart,
	\begin{equation}
		\rho_{nm}(\vx) = \|\vx - \vs_n\| + \|\vx - \vs_m\|,
		\label{eq:rangesum}
	\end{equation}
	a clock offset $\delta_{nm}$ translates the whole profile of the scene by $c\,\delta_{nm}$, for every scatterer at once, on the imaging grid or not. The range-compressed envelope $e_{nm}(t) = \sum_\ell |y_{nm\ell}(t)|^2$ is such a profile. A clock offset is thus the action of the translation group on the profile, estimated by correlating the measured envelope with a predicted one over all scatterers.

	\section[G2Cal: Correlation on groups, fusion on the sensor graph]{\gcal{}: Correlation on groups,\\fusion on the sensor graph}
	\label{sec:coarse}

	\gcal{} follows three steps for poses and clocks: a representation in which the error is a group action, a correlation per pair, and a robust least-squares fit on the graph.

	\subsection{Monostatic images and intensity features}

	The monostatic image $I_{nn}$ of every node is formed with the prior pose and zero clock, and turned into the feature
	\begin{equation}
		F_n = G_n + \mathcal R_\psi(G_n),\qquad G_n = \Big(\frac{|I_{nn}|^2}{\mu_n}\Big)^{\kappa},
		\label{eq:feature}
	\end{equation}
	where $\mu_n$ is the mean of $|I_{nn}|^2$ over the grid, which removes the received power, $\kappa = 1/2$ at initialization, a trade-off between the intensity, dominated by the strongest scatterers, and the logarithm, dominated by noise, and $\mathcal R_\psi$ is a small residual convolutional network with zero-initialized last layer.

	\subsection[Pairwise correlation on SE(2)]{Pairwise correlation on $\SE(2)$}
	\label{sec:corr}

	For every ordered pair $(a, b)$ the mean-subtracted features are cross-correlated by FFT,
	\begin{equation}
		R_{ab}(\vk, \phi) = \sum_{\vx} \tilde F_a(\vx + \vk)\,\tilde F^{\phi}_b(\vx),
		\label{eq:corr}
	\end{equation}
	where $\tilde F^{\phi}_b$ is the feature of $b$ rotated by $\phi$ about its prior node center, $\tilde F^{\phi}_b(\vx) = \tilde F_b\big(\bar\vs_b + \mathbf Q(\phi)^{\mathsf T}(\vx - \bar\vs_b)\big)$, with $\phi$ in a finite set $\Phi$. By \eqref{eq:shift}, the maximizer over a window $W$ of half-width $3\sqrt2\,\sigma_s + 1$\,m per axis estimates the relative pose error, and the normalized peak $q_{ab}$, clipped to $[0, 1]$, is kept as a quality:
	\begin{equation}
		\begin{gathered}
			(\vz_{ab}, \phi_{ab}) = \argmax_{\mathclap{\vk \in W, \phi \in \Phi}} R_{ab}(\vk, \phi),\\
			q_{ab} = \frac{R_{ab}(\vz_{ab}, \phi_{ab})}{\|\tilde F_a\|\,\|\tilde F^{\phi_{ab}}_b\|}.
		\end{gathered}
		\label{eq:lag}
	\end{equation}
	The maximizer parametrizes the relative error $g_a g_b^{-1}$ of \eqref{eq:shift} as a rotation by $\phi_{ab}$ about $\bar\vs_b$ followed by the translation $\vz_{ab}$:
	\begin{equation}
		\phi_{ab} = \phi_a - \phi_b,\qquad \mathbf Q(\phi_a)(\vs_a - \vs_b) = \bar\vs_a - \bar\vs_b - \vz_{ab}.
		\label{eq:se2rel}
	\end{equation}
	The lag is therefore a difference of node errors, $\vz_{ab} = \vDelta_a - \vDelta_b$, only for $\phi_a = 0$. Otherwise it also contains $(\mathbf I - \mathbf Q(\phi_a))(\vs_a - \vs_b)$, of order $|\phi_a|\,\|\vs_a - \vs_b\|$, a few centimeters for the orientation errors and node separations of Section~\ref{sec:setup}.
	The rotations are scanned on features decimated by four, and only the best rotation is correlated at full resolution. The peaks in position and angle are refined by parabolic interpolation at inference and by a differentiable soft-argmax in training. Correlating all $N(N-1)$ ordered pairs, instead of $N-1$ against a reference, provides redundancy against spurious peaks.

	\subsection{Synchronization on the sensor graph}
	\label{sec:graph}

	The measurements \eqref{eq:se2rel} are relative poses on the complete graph, with node 0 as the reference ($\vs_0 = \bar\vs_0$, $\phi_0 = 0$). The rotations $\phi_{ab}$ are differences of node errors and are fused first, by weighted least squares with $\phi_0 = 0$, since $\Phi$ already bounds a spurious angle. With the estimated $\hat\phi_n$, \eqref{eq:se2rel} is linear in the positions. With the measured baseline $\mathbf m_{ab} = \mathbf Q(\hat\phi_a)^{\mathsf T}(\bar\vs_a - \bar\vs_b - \vz_{ab})$, the positions solve
	\begin{equation}
		\hat{\vs} = \argmin_{\vs:\,\vs_0 = \bar\vs_0} \sum_{(a,b)} w_{ab}\, \rho_H\big(\|\mathbf m_{ab} - \vs_a + \vs_b\|\big),
		\label{eq:graph}
	\end{equation}
	where $w_{ab} = q_{ab}^{\gamma}$ (also used for the rotations), $\rho_H$ is the Huber loss (quadratic below 0.5\,m), minimized by iteratively reweighted least squares, and the learnable $\gamma > 0$ (4 at initialization) sharpens the dependence of the weight on the quality, which lets the correct peaks outweigh a wrong one. This two-stage, rotation-first synchronization is exact on $\SE(2)$ for exact rotations. With noisy rotations it approximates the joint estimate on the group, and a residual error $\hat\phi_a - \phi_a$ leaves an error of order $|\hat\phi_a - \phi_a|\,\|\vs_a - \vs_b\|$ on each measured baseline $\mathbf m_{ab}$. The node-wise estimate is reciprocal and cycle-consistent by construction, unlike the noisy pairwise measurements.

	\subsection{Clock offsets in the bistatic-polar chart}
	\label{sec:envelope}

	By Section~\ref{sec:geo-clock}, the clock offset of pair $(n, m)$ is the shift between $e_{nm}(t)$ and a profile predicted from the intensity image of node $0$, back-projected with replicas divided by their path gain, weighted by the two-way path loss of the pair:
	\begin{align}
		\hat e_{nm}(t) &= \sum_{\vx \in \hat{\mathcal E}_{nm}(t)} \frac{|I_{00}(\vx)|^2}{\|\vx - \hat\vs_n\|^2\,\|\vx - \hat\vs_m\|^2}, \label{eq:profile}\\
		\hat{\mathcal E}_{nm}(t) &= \big\{\vx:\ \hat\rho_{nm}(\vx)/c \in [t - T_s/2,\, t + T_s/2)\big\}, \nonumber
	\end{align}
	where $\hat{\mathcal E}_{nm}(t)$ is the elliptical ring of pixels whose range sum $\hat\rho_{nm}$, computed as in \eqref{eq:rangesum} from the coarse positions, falls in the fast-time cell at $t$, of width the sampling interval $T_s$. Clocks are therefore estimated after positions. The mean-subtracted square roots of the profiles, $\tilde e_{nm}$ and $\tilde{\hat e}_{nm}$, are correlated within $\pm(4\sqrt2\,\sigma_{\rm TO} + 3\,\mathrm{m}/c)$, for a prior timing offset (TO) deviation $\sigma_{\rm TO}$, with sub-sample refinement and quality as in \eqref{eq:lag}:
	\begin{equation}
		L_{nm} = \argmax_k \sum_t \tilde e_{nm}(t + k)\,\tilde{\hat e}_{nm}(t),
		\label{eq:envlag}
	\end{equation}
	which equals $\delta_{nm} + t_{\rm off}$. The offset $t_{\rm off}$ between the envelope and the phase center of the pulse is common to all pairs, and its median over the monostatic pairs, where $\delta_{nn} = 0$, is subtracted from every bistatic shift. The envelopes of $(n, m)$ and $(m, n)$ hold the same scatterers delayed by $\pm\delta_{nm}$, and their direct correlation gives $2\delta_{nm}$, a second, model-free measurement for a static scene and envelopes of equal bandwidth. Both are differences of node delays and enter, as separate edges weighted by $q^\gamma$, a robust least squares as in \eqref{eq:graph} (with Huber threshold $0.3\,\mathrm m/c$, $\delta_0 = 0$), and $\hat\delta_{nm} = \hat\delta_n - \hat\delta_m$.

	\section{Learnable Components and Training}
	\label{sec:learn}

	All learnable parts start at the model-based setting. The exponent $\kappa$ and the residual network $\mathcal R_\psi$ in \eqref{eq:feature}, the soft-argmax temperature of \eqref{eq:lag} and the exponent $\gamma$ in \eqref{eq:graph} amount to 412 parameters in all. The untrained network is therefore the model-based estimator of Section~\ref{sec:coarse}. Gradients flow through the soft-argmax peaks and the differentiable least squares. The clocks are trained only through the weights $q^\gamma$ and through the positions that shape the predicted profiles.

	Supervision takes two forms, both relative to node 0. With known positions and clocks, a Huber loss in wavelength units, quadratic below one,
	\begin{equation}
		\mathcal L_{\rm par} = \frac{1}{|\mathcal T|}\sum_{\varepsilon \in \mathcal T}\rho_H(\varepsilon/\lambda),
		\label{eq:lparam}
	\end{equation}
	averages over the set $\mathcal T$ of the $2(N-1)$ coordinates of $\hat\vs_n - \vs_n$, $n \ge 1$, and the $N(N-1)$ clock errors $c\,(\hat\delta_{nm} - \delta_{nm})$. Where the orientations are searched, the loss also includes $0.1\,\mathcal L_{\rm orient}$, where $\mathcal L_{\rm orient}$ averages $\rho_H\big((\hat\phi_n - \phi_n)\bar R/\lambda\big)$ over $n \ge 1$. The mean distance $\bar R$ of the nodes from the scene center turns an angular error into the displacement it causes. The second form uses only the perfectly synchronized stack $I^\star_{nm}$. With $\Omega$ the pixels of patches smaller than a resolution cell around the peaks of the monostatic image of node 0, the incoherent fusion at the estimate $\hat{\boldsymbol\eta}$ is compared with the perfect one by normalized correlation,
	\begin{equation}
		\begin{gathered}
			\mathcal L_{\rm img} = 1 - \frac{\langle P, P^\star\rangle_{\Omega}}{\|P\|_\Omega\,\|P^\star\|_\Omega},\\
			P = \sum_{nm} |I_{nm}(\cdot;\hat{\boldsymbol\eta})|^2,\qquad P^\star = \sum_{nm} |I^\star_{nm}|^2,
		\end{gathered}
		\label{eq:lcimg}
	\end{equation}
	where $I_{nm}(\cdot;\hat{\boldsymbol\eta})$ is formed with every array de-rotated by its estimated orientation, which sharpens the fusion only when the whole pose is correct. Back-projection is differentiable, the loss basin spans a resolution cell, and its reference calibration can come from a scene survey. Both losses are gauge-invariant.

	\section{Experimental Results}
	\label{sec:results}

	We compare \gcal{}, untrained and trained with each loss of Section~\ref{sec:learn}, with the co-registration baseline on simulated automotive scenes with varying node count, SNR and anisotropy.

	\begin{figure}[t]
		\centering
		\subfloat[Uncalibrated]{\includegraphics[height=1.22in]{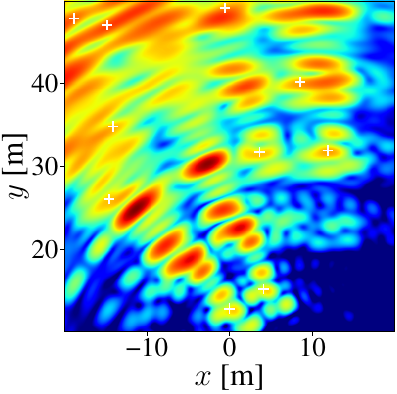}\label{fig:example-a}}\hspace{1pt}%
		\subfloat[Baseline]{\includegraphics[height=1.22in]{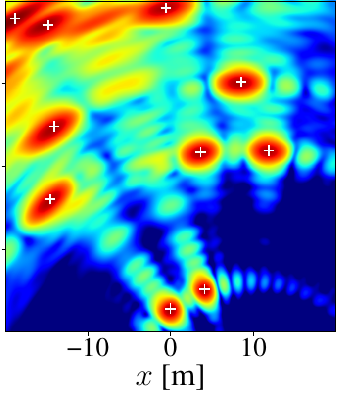}\label{fig:example-b}}\hspace{1pt}%
		\subfloat[\gcal{}]{\includegraphics[height=1.22in]{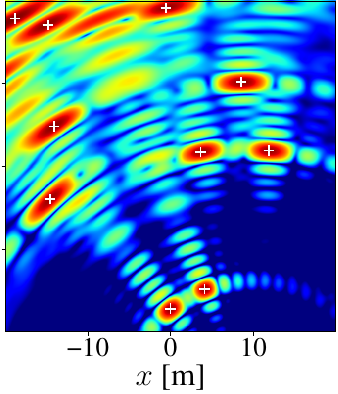}\label{fig:example-c}}
		\caption{Peak-normalized incoherent fusion [dB] of 4 nodes 1\,m apart in a row with 10 targets (+), prior errors of 2\,m along the row, 1.4\,m across, $\sigma_\phi = 0.5^\circ$: (a) uncalibrated (1.55\,m), (b) co-registration (15\,cm), (c) \gcal{} (79\,mm).}
		\label{fig:example}
		\vspace{-8pt}
	\end{figure}

\subsection{Setup}
	\label{sec:setup}

	\textbf{Dataset generation.} We use the radar simulator of \cite{tagliaferri2024} with $N = 4$ nodes, each with a 10\,GHz radar of 100\,MHz bandwidth in its own sub-band and a 20-element receive array. Every scene has 5, 10 or 15 point scatterers over a $40 \times 40$\,m area, imaged on a 6\,cm grid at a single-pair resolution of 1.5\,m in range and 2\,m in cross-range at 20\,m (4\,m at 40\,m). Every node is drawn at 15 to 40\,m from the area center, within an arc of $160^\circ$, with its array pointed at the center, and is kept if the area is in its $120^\circ$ field of view and the nodes already placed are 3 to 12\,m away. The prior positions have Gaussian errors of $\sigma_s = 1.5$\,m per axis, about one range cell, and the orientations of $\sigma_\phi \in \{0, 0.5^\circ\}$ (the heading accuracy of on-board navigation) searched every $0.25^\circ$ up to $2^\circ$, except node 0, the reference, whose prior pose is exact. The clocks have $\sigma_{\rm TO} = 50$\,ns and the SNR is 20\,dB. The scatterers are isotropic except in Section~\ref{sec:aspect}. Training uses 810 scenes (648/162 for training/validation) and testing 108 others, shared by both $\sigma_\phi$.

	\textbf{Training and baseline.} Training runs for 20 epochs of Adam (learning rate $10^{-3}$, one scene per step, $\approx$ 250\,s per epoch on an NVIDIA A100 GPU) and keeps the epoch of lowest validation median error (the last with image supervision). The patches of \eqref{eq:lcimg} have a half-width of 0.4\,m. $\mathcal R_\psi$ is two $5 \times 5$ convolutions with 8 hidden channels and a GELU (409 weights). The baseline is the coarse step of \cite{tagliaferri2024}, which co-registers every node to node 0, with the same prior and reference as \gcal{}, by re-forming its monostatic image on a $\pm 3\sigma_s$ position grid (quarter-cell step, no orientation search), and takes each clock offset as half the delay difference of the strongest echoes of reciprocal pairs.

	\begin{figure}[t]
		\centering
		\includegraphics[width=\columnwidth]{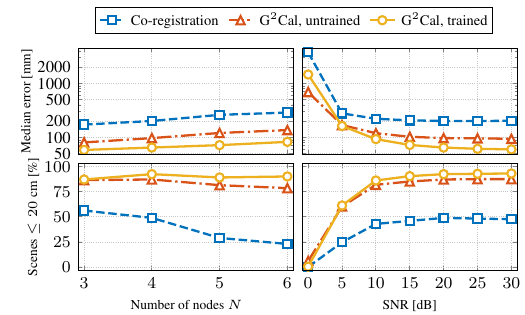}
		\caption{Median error (top) and share below 20\,cm (bottom) against $N$ at 20\,dB (left) and the SNR with $N = 4$ (right). 300 layouts per point (10 targets, $\sigma_s = 1.5$\,m, $\sigma_\phi = 0.5^\circ$), trained \gcal{} with parameters (Table~\ref{tab:main}).}
		\label{fig:curves}
		\vspace{-8pt}
	\end{figure}

	\textbf{Metrics.} We report the root-mean-square error (RMSE) over nodes of the relative position error (median, $p_{90}$ and share of scenes below 20\,cm, a tenth of the single-pair resolution), the median RMSE of the differential timing offsets (DTO) and of the orientation error relative to node 0 (a priori median $0.43^\circ$), the peak signal-to-noise ratio (PSNR) of the peak-normalized intensity of the incoherent fusion against the perfect one, its entropy $-\sum_p q_p \ln q_p$, with $q_p$ the intensity normalized to unit sum, and the time per scene.

	\subsection{Synchronization accuracy}
	\label{sec:main-results}

	\begin{table*}[t]
		\centering
		\caption{Accuracy on 108 random layouts (3--12\,m separations, isotropic scatterers), prior deviations $\sigma_s$ per axis and $\sigma_\phi$, training at $\sigma_s = 1.5$\,m, $\sigma_\phi = 0.5^\circ$. Position RMSE (median, $p_{90}$, share $\le 20$\,cm), median clock error, mean PSNR, entropy and time per scene.}
		\label{tab:main}
		\setlength{\tabcolsep}{3pt}\footnotesize
		\begin{tabular}{llrrrrrrr}
			\toprule
			Dataset & Calibration & Median [mm] & $p_{90}$ [mm] & $\le 20$\,cm [\%] & DTO [ps] & PSNR [dB] & Entropy & Time [s] \\
			\midrule
			$\sigma_s = 1.5$\,m, & Co-registration + reciprocal DTO \cite{tagliaferri2024} & 141.1 & 820 & 69 & 731 & 38.7 & 11.506 & 18.40 \\
			$\sigma_\phi = 0$ & \gcal, untrained & 68.1 & 183 & 94 & 48 & 46.0 & 11.434 & 0.19 \\
			 & \gcal, trained (perfect image) & 51.7 & 108 & 94 & 47 & 49.1 & 11.434 & 0.21 \\
			 & \gcal, trained (parameters) & 46.1 & 99 & 94 & 47 & 49.3 & 11.435 & 0.23 \\
			\midrule
			$\sigma_s = 1.5$\,m, & Co-registration + reciprocal DTO \cite{tagliaferri2024} & 218.7 & 762 & 44 & 731 & 36.9 & 11.509 & 19.06 \\
			$\sigma_\phi = 0.5^\circ$ & \gcal, untrained (translations only) & 154.3 & 259 & 71 & 48 & 43.0 & 11.437 & 0.19 \\
			 & \gcal, untrained (translations + rotations) & 96.5 & 245 & 88 & 48 & 43.5 & 11.433 & 0.37 \\
			 & \gcal, trained (perfect image) & 67.3 & 150 & 94 & 47 & 45.6 & 11.434 & 0.36 \\
			 & \gcal, trained (parameters) & 65.4 & 170 & 94 & 47 & 45.9 & 11.433 & 0.36 \\
			\bottomrule
		\end{tabular}
	\end{table*}

	With $\sigma_\phi = 0$ (Table~\ref{tab:main}), the untrained \gcal{} halves the median error of the baseline, from 141 to 68\,mm, and reduces the clock error from 731 to 48\,ps. Training brings the median to 46\,mm and $p_{90}$ to 99\,mm, and the perfect image alone, with no calibration labels, to 52 and 108\,mm.

	An orientation error of $0.5^\circ$ shifts every monostatic image by 13 to 35\,cm at the node ranges of 15 to 40\,m. Co-registration then degrades to 219\,mm and 44\% of successful scenes in 19.1\,s per scene, and \gcal{} restricted to translations reaches 154\,mm. Searching the rotations reaches 96\,mm (88\%) in 0.37\,s, and training 65\,mm (94\%) with the parameters and 67\,mm (94\%) with the image. The orientation error drops from $0.43^\circ$ to $0.25^\circ$ untrained, $0.23^\circ$ with the parameters and $0.24^\circ$ with the image-only network, never supervised on it. The entropy drops from 11.509 to 11.437 with translations and 11.433 with rotations, against 11.429 for the perfect fusion.

	Co-registration re-forms every image at $G \approx 530$ trial positions of a quarter-cell grid over $\pm 3\sigma_s$ per axis, i.e., $O(NGLP)$ for $L$ receive elements and $P$ pixels, whereas \gcal{} forms each image once and correlates $N(N-1)$ pairs over $|\Phi|$ rotations by FFT, i.e., $O(NLP + N^2|\Phi|P\log P)$: 520 against 16\,GFLOP per scene, with one FLOP per real operation and $5n\log_2 n$ per FFT of size $n$. On the unseen layout of Fig.~\ref{fig:example}, co-registration leaves 15\,cm and blurs the targets, whereas the trained \gcal{} focuses them at 79\,mm.

\subsection{Generalization over number of nodes and SNR conditions}
	\label{sec:sweeps}

	Fig.~\ref{fig:curves} applies the same estimators to 300 new scenes per point. From three to six nodes the trained \gcal{} goes from 59 to 83\,mm with 87 to 93\% below 20\,cm, the untrained one from 81 to 137\,mm and from 87 to 79\%, and the baseline from 172 to 288\,mm and from 56 to 23\%. More nodes bring more pairs whose resolution cells are mutually rotated and correlate less, which the graph down-weights, and only the graph depends on $N$. Therefore, \gcal{} generalizes without retraining, with orientation errors of $0.22^\circ$--$0.28^\circ$. Against the SNR the curves are flat above 15\,dB, where resolution and peak biases set the error. Training still reduces the error at 10\,dB (93 against 120\,mm) and matches the untrained module at 5\,dB (163 against 169\,mm), where noise dominates the biases learned at 20\,dB. At 0\,dB every estimator fails.

	\subsection{Evaluation on anisotropic scatterers}
	\label{sec:aspect}

	The echoes of extended targets change with the direction of observation. We draw the reflectivity of every scatterer as a complex Gaussian process over the bistatic aspect angle $\vartheta$, with correlation $\exp(-\Delta\vartheta^2 / 2\sigma_\vartheta^2)$, and test $\sigma_\vartheta = 10^\circ$ on the scenes of Table~\ref{tab:main} with $\sigma_\phi = 0.5^\circ$. The median position error of the baseline grows from 219 to 272\,mm and its clock error from 731 to 939\,ps, with 31\% of the scenes below 20\,cm. The untrained \gcal{} goes from 96 to 134\,mm and from 88 to 71\% below 20\,cm, with the clock error at 51\,ps. The image-supervised network, trained on isotropic scatterers, stays the most accurate of the three, from 67 to 105\,mm with 76\% below 20\,cm. Hence, image supervision retains its advantage on unseen scatterers, while losing as many scenes below 20\,cm.

	\section{Conclusion}
	\label{sec:conclusion}

	We presented \gcal{}, a geometric coarse-calibration scheme for phase-free multistatic imaging. It recovers pose errors as rigid motions of monostatic images and clock offsets as translations of bistatic envelopes by correlation, and fuses them on the sensor graph. On simulated automotive layouts, the untrained method reduces the median position error from $219$ to $96$~mm and the clock error from $731$ to $48$~ps, with thirty times fewer operations than co-registration. A $412$-parameter residual refinement attains $65$~mm with parameter supervision and $67$~mm with image supervision, which also remains the most accurate of the estimators tested under anisotropic scattering, and generalizes from three to six nodes and down to $10$~dB of SNR. This coarse stage provides the initialization required for phase-coherent fusion, to be assessed on real-world data, with multipath and clutter, in future work.

\bibliographystyle{IEEEtran}
	\bibliography{bibliography}

\end{document}